\documentclass[12pt,a4paper]{article}
\usepackage[T1]{fontenc}
\usepackage{amsmath,amssymb,amsthm}
\usepackage{thmtools,thm-restate}
\usepackage{fullpage}
\usepackage{enumitem}
\usepackage{xcolor}
\definecolor{citec}{HTML}{324FDA}
\definecolor{linkc}{HTML}{A0111A}
\definecolor{urlc}{HTML}{B55C87}
\usepackage[colorlinks,citecolor=citec,linkcolor=linkc,urlcolor=urlc,breaklinks]{hyperref}
\usepackage{cleveref}
\makeatletter
\@ifundefined{newcounteralias}{}{%
  \renewcommand\thmt@autorefsetup{%
    \@xa\def\csname\thmt@envname autorefname\@xa\endcsname\@xa{\thmt@thmname}}%
}
\makeatother

\newtheorem{theorem}{Theorem}[section]
\newtheorem{proposition}[theorem]{Proposition}
\newtheorem{lemma}[theorem]{Lemma}
\newtheorem{corollary}[theorem]{Corollary}
\newtheorem{claim}[theorem]{Claim}
\crefname{claim}{claim}{claims}
\Crefname{claim}{Claim}{Claims}
\newtheorem{definition}[theorem]{Definition}
\newtheorem{fact}[theorem]{Fact}

\newtheorem{remark}[theorem]{Remark}
\newcommand{\excontname}{}
\newtheorem*{excontinner}{\excontname}

\newcommand{\ip}[2]{\langle #1,#2\rangle}
\newcommand{\Enc}{\operatorname{Enc}}
\newcommand{\Ftwo}{\mathbb{F}_2}
\newcommand{\F}{\mathbb{F}}
\newcommand{\E}{\mathbb{E}}

\newcommand{\enc}{\mathsf{Enc}}
\newcommand{\dec}{\mathsf{Dec}}

\title{Explicit Binary Codes for List-Decoding from a Constant Number of Edits}
\author{
Roni Con\thanks{\raggedright School of Electrical \& Computer Engineering, Tel Aviv University. Email \href{mailto:ronicon@tauex.tau.ac.il}{\texttt{ronicon@tauex.tau.ac.il}}.}
\and
Ryan Gabrys\thanks{\raggedright Qualcomm Institute, University of California San Diego, San Diego, CA, USA. Email \href{mailto:rgabrys@ucsd.edu}{\texttt{rgabrys@ucsd.edu}}.}
\and
Shubhransh Singhvi\thanks{\raggedright Department of Computer Science, Technion---Israel Institute of Technology, Haifa, Israel and Fuzzy Dynamics, Bengaluru, India.
Email \href{mailto:shubhranshsinghvi2001@gmail.com}{\texttt{shubhranshsinghvi2001@gmail.com}}.}
\and
Eitan Yaakobi\thanks{\raggedright Henry and Marilyn Taub Faculty of Computer Science, Technion---Israel Institute of Technology, Haifa, Israel. Email \href{mailto:yaakobi@cs.technion.ac.il}{\texttt{yaakobi@cs.technion.ac.il}}.\\
\textit{Authors are listed alphabetically.}}
}
\date{}
\hypersetup{pdftitle={Explicit Binary Codes for List-Decoding from a Constant Number of Edits},pdfauthor={Roni Con, Ryan Gabrys, Shubhransh Singhvi, Eitan Yaakobi}}

\begin{document}
\maketitle
\thispagestyle{empty}
\begin{abstract}
For fixed $t\ge2$ and $\ell\ge1$, we construct binary codes of every sufficiently large block length $n$ that can be list-decoded from any combination of at most $t$ insertions, deletions, and substitutions in total.
The list size is at most $\ell$ and the redundancy is at most
\[
 t\left(1+\frac{1}{\ell}\right)\log_2 n-\log_2\ell+O_t(1),
\]
matching the standard random-coding bound up to an additive constant.
Construction, encoding, and list decoding take deterministic polynomial time for fixed $t$ and $\ell$.
Our construction generalizes the explicit and efficient unique-decoding construction of Gabrys, Singhvi, and Yaakobi (2026).

As an application, we use a reduction due to Con and Li (2026, IEEE Transactions on Information Theory) to obtain a deterministic polynomial-time construction of codes for oblivious deletions.
For any fixed $\delta>0$ and $0<\eta<1/2$, the resulting codes correct $t$ oblivious deletions with error probability at most $\eta$ and redundancy at most
\[
 (t+\delta)\log_2 n+O_{t,\delta,\eta}(\log\log n).
\]
Thus, the coefficient of $\log n$ can be made arbitrarily close to $t$, the leading coefficient in the redundancy lower bound of Con and Li.
\end{abstract}
\clearpage
\tableofcontents
\clearpage

\section{Introduction}

Edit errors come in three forms: insertions, deletions, and substitutions. Each presents a different challenge, and designing a code that handles all three makes the task considerably more difficult.
An insertion introduces an extra symbol anywhere in the transmitted word, while a deletion removes a symbol without marking its position, unlike an erasure, which leaves a marked gap. A substitution flips a bit to its opposite value.

Codes correcting edit errors pose an intriguing theoretical challenge and have practical applications. Notable examples include document-exchange protocols and DNA-based storage systems.
DNA-based storage can store data at high density and preserve it for long periods.
Errors introduced during writing (synthesis), storage, or reading (sequencing) can cause insertions, deletions, and substitutions~\cite{CGK2012,Goldman2013,HMG2019}. Edit-correcting codes are crucial for recovering the original data in such systems.
For surveys of coding methods for DNA storage, see~\cite{sima2023error,sabary2024survey,milenkovic2024dna}.

The study of codes correcting substitutions goes back to the work of Shannon~\cite{Shannon1948} and Hamming~\cite{Hamming1950}, and the theory of codes correcting insertions and deletions originated in the work of Levenshtein~\cite{Lev1966} and Dobrushin~\cite{Dob67}.
Levenshtein proved that a fixed-length code corrects up to $t$ deletions if and only if it corrects any combination of at most $t$ insertions and deletions in total.
Most subsequent work has treated substitutions separately from insertions and deletions. 
This distinction is deliberate. 
Substitutions leave the transmitted and received words aligned, and substitution-correcting codes depend heavily on that alignment. 
By contrast, even one insertion or deletion shifts every bit that follows by one position, disrupting synchronization and making decoding harder. We refer the reader to the following surveys on codes correcting insertions and deletions~\cite{cheraghchi2020overview,HSSurvey2021}.

In this work, we study the problem of constructing \emph{low-redundancy list-decodable codes} against a \emph{constant number} of edit errors.
Namely, suppose that we transmit a binary word and an adversary makes at most $t$ edits.
The receiver sees the edited word, but does not know which edits were made.
The decoder must return all codewords within $t$ edits of the received word, and we require this list to have size at most $\ell$.
How much redundancy suffices for $t$ edits when the list size is limited to $\ell$?

For a prescribed list size $\ell$, the standard random-coding bound guarantees binary codes with redundancy at most $t(1+1/\ell)\log n-\log\ell+O_t(1)$.
We show that an explicit and efficient code attains this bound.
A consequence concerns oblivious deletions, where the adversary chooses the positions to delete independently of the encoder's private randomness.
We apply the reduction of Con and Li~\cite{con2026oblivious} to our list-decodable codes.
For every fixed error probability $0<\eta<1/2$, choosing a sufficiently large constant list size yields efficient codes for $t$ oblivious deletions whose redundancy has a $\log n$ coefficient arbitrarily close to $t$, the leading coefficient in the information-theoretic lower bound of Con and Li~\cite[Proposition~1.2]{con2026oblivious}.

Our construction builds on the unique-decoding construction of Gabrys, Singhvi, and Yaakobi~\cite{Companion2026}, who partition the binary words of length $n$ into syndrome classes and construct a code correcting $t$ edits by selecting codewords from a single class.
Within this class, they retain only those words that are not \emph{confusable} with any other word in the same class.
Here, two distinct words are confusable if they can give rise to the same received word after at most $t$ edits to each.

We extend this approach to list decoding by selecting codewords from the union of many syndrome classes.
To determine which classes to combine, we assign a label to each syndrome class and group together classes that receive the same label.
In addition to discarding confusable words within each class, we discard any $\ell+1$ words from distinct classes in the same group that can give rise to a common received word.
We show how to assign these labels deterministically in polynomial time so that at least one group retains sufficiently many codewords to attain the random-coding bound.

\subsection{Our results}\label{sec:our_result}\label{sec:error-model}

An \emph{edit} is an insertion, deletion, or substitution of a single bit. The edit distance between two words $x$ and $y$, denoted by $d_{\rm E}(x,y)$, is the minimum number of edits needed to turn $x$ into $y$.
A binary code $C$ of block length $n$ is a subset of $\Ftwo^n$, where $\Ftwo$ denotes the field with two elements. Its redundancy is $r(C)\triangleq n-\log|C|$, where all logarithms have base two.

Given a positive integer $t$ and a received word $y$, we define the list of codewords at edit distance at most $t$ from $y$ as 
\[
 \mathcal L_{C,t}(y) \triangleq \{x\in C:d_{\rm E}(x,y)\le t\}.
\]
Only received words of lengths between $n-t$ and $n+t$ can give a nonempty list.
\begin{definition}[$(t,\ell)$-list-decodable code]
A code $C\subseteq\Ftwo^n$ is \emph{$(t,\ell)$-list-decodable from edits} if $|\mathcal L_{C,t}(y)|\le\ell$ for every binary word $y$.
\end{definition}

Our result is the following.

\begin{restatable}{theorem}{mainTheorem}\label{thm:main}
Fix integers $t\ge2$ and $\ell\ge1$.
For all sufficiently large $n$, there is a binary code $\mathcal C\subseteq\F_2^n$ that can be list-decoded from any combination of at most $t$ insertions, deletions, and substitutions in total, with list size at most $\ell$ and redundancy at most
\[
 t\left(1+\frac1\ell\right)\log n-\log\ell+O_t(1).
\]
Constructing the code deterministically takes $O_{t,\ell}(n^{3t(\ell+1)+1})$ time.
Encoding a message and list decoding a received word can each be done deterministically in time $O_{t,\ell}(n^{3t(\ell+1)+2})$.
\end{restatable}
Theorem~\ref{thm:main} covers $t\ge 2$. The following remark treats the single-edit case.
\begin{remark}[The case $t=1$]\label{rem:single-edit}
For a single edit and list size $1\le\ell\le n+1$, the optimal redundancy is $\log n-\log\ell+O(1)$.
Indeed, counting the $n+1$ words at Hamming distance at most one from each codeword gives the lower bound $\log(n+1)-\log\ell$.
To obtain the upper bound, we use an idea from Lin~\cite{Lin2026} for the deletion-only case and extend it to the edit case. For each $0\leq a<2n$, Levenshtein defined the extended VT code
\[
 C_a=\left\{x\in\Ftwo^n:
 \sum_{i=1}^n ix_i\equiv a\pmod{2n}\right\}.
\]
He proved that every code $C_a$ can correct a single edit~\cite[Theorem~2]{Lev1966}. 

Consider a fixed set of $2^{\lfloor\log \ell \rfloor}$ syndromes $S\subseteq \{0,1,\ldots,2n-1 \}$ known to both the encoder and decoder.
We use the first $\lfloor\log\ell\rfloor$ message bits to specify a syndrome $a$ from this set.
We encode the remaining message bits into $C_a$ using the systematic encoder of Saowapa, Kaneko, and Fujiwara~\cite{SKF1999}, as described for arbitrary $a$ by Cai et al.~\cite[Section~II-C, Encoder~L]{CCGKN2021}.
This gives redundancy
\[
 \lceil\log n\rceil+1-\lfloor\log\ell\rfloor
 =\log n-\log\ell+O(1).
\]
Since the resulting code is contained in the union of at most $\ell$ extended VT codes, it is $(1,\ell)$-list-decodable from edits.
Efficient list decoding follows by first enumerating all length-$n$ words within one edit of the received word to select the words whose syndromes lie in $S$ and then checking membership in the code by re-encoding. 
We therefore focus on $t\ge2$.
\end{remark}

For $\ell=1$, Theorem~\ref{thm:main} recovers the $2t\log n+O_t(1)$ redundancy guarantee of Gabrys, Singhvi, and Yaakobi~\cite{Companion2026} for unique decoding from edits.
For $t=\ell=2$, the redundancy is at most $3\log n+O(1)$ for any two edits.
More generally, allowing a list of size $\ell > 1$ reduces the coefficient of $\log n$ from $2t$ to $t+t/\ell$ in this construction.

For general fixed $t$ and $\ell$, Li, Gabrys, and Farnoud~\cite{LGF2026} obtained systematic codes that are list-decodable from any combination of at most $t$ edits with list size at most $\ell$ and redundancy $(3+1/\ell)t\log n+O_{t,\ell}(\log\log n)$.
Theorem~\ref{thm:main} reduces the coefficient of $\log n$ from $(3+1/\ell)t$ to $(1+1/\ell)t$ and gives a deterministic polynomial-time construction. Our construction does not guarantee systematic encoding.

\paragraph{The list-decoding benchmark.}\label{sec:previous-exist-bounds}

Let $r_{t,\ell}(n)$ denote the minimum redundancy of a binary code of block length $n$ that is $(t,\ell)$-list-decodable from edits.
We have the following bounds on $r_{t,\ell}(n)$.
\begin{proposition}\label{prop:benchmarks}
Fix positive integers $t$ and $\ell$. For all sufficiently large $n$,
\begin{equation}\label{eq:upper-bound}
 t\log n-\log\ell-O_t(1)\leq r_{t,\ell}(n)\le t\left(1+\frac1\ell\right)\log n-\log\ell+O_t(1).
\end{equation}
\end{proposition}
\begin{proof}
For the lower bound, it suffices to consider substitutions.
Let $C$ be a $(t,\ell)$-list-decodable code.
Each $x\in C$ gives $\binom nt$ distinct received words by substituting exactly $t$ bits.
Each such received word arises from at most $\ell$ codewords, so $|C|\binom nt\le\ell 2^n$.
This proves the lower bound.

For the upper bound, include each word of $\Ftwo^n$ in $C$ independently with probability $p$. Let $X$ be the number of pairs $(y,L)$ with $L\subseteq C$ of size $\ell+1$ and $d_{\rm E}(x,y)\le t$ for every $x\in L$.
Starting from a word of length at most $n+t$, we have $O(n+t)$ choices for each of at most $t$ edits.
Thus there are at most $c_t n^t$ such edit scripts, where $c_t$ is a positive integer depending only on $t$.
Since $|y|\le n+t$ for every possible received word, at most $c_t n^t$ words of length $n$ lie within $t$ edits of $y$.
The number of possible received words is at most $\sum_{j=0}^{n+t}2^j<2^{n+t+1}$.
Thus
\[
 \E[X]\le 2^{n+t+1}\binom{c_t n^t}{\ell+1}p^{\ell+1}.
\]
For sufficiently large $n$, choose $p>0$ so that the right-hand side equals $p2^{n-1}$.
Then $\E[|C|-X]\ge p2^{n-1}$, so some $C$ satisfies $|C|-X\ge p2^{n-1}$.
Removing at most one word from each forbidden list leaves a $(t,\ell)$-list-decodable code of size at least $p2^{n-1}$.
Its redundancy is therefore at most
\[
 1-\log p=1+\frac{t+2+\log\binom{c_t n^t}{\ell+1}}{\ell}.
\]
Using $\binom{k}{\ell+1}\le(ek/(\ell+1))^{\ell+1}$ with $k=c_t n^t$ gives the upper bound in~\Cref{prop:benchmarks}.
\end{proof}

\subsection{More related work}

\paragraph{List decoding from a fixed number of edits.}

For two deletions and list size two, Guruswami and H{\aa}stad~\cite[Theorem~1.2]{GH2021} constructed an efficiently encodable code with redundancy $3\log n+O(\log\log n)$ and linear-time list decoding.
For the same list size, earlier work considered one deletion together with one substitution~\cite{GGRW2023,SCN2022}.
For any pair of edits, Sun and Ge~\cite{SG2024} obtained redundancy $4\log n+O(\log\log n)$ with list size two.
The systematic codes of Li, Gabrys, and Farnoud~\cite{LGF2026} discussed in Section~\ref{sec:our_result} admit polynomial-time encoding and list decoding for fixed $t$ and $\ell$.
Their construction uses a cover-free family obtained probabilistically.

For fixed $t$, Kas Hanna and El Rouayheb~\cite{HER2019} studied list decoding of their systematic Guess \& Check codes from $t$ deletions.
With their choice of parameters, these codes have redundancy $2t(t+1)\log n+O_t(1)$ and polynomial-time encoding and list decoding.
Their Theorem~2 gives a constant worst-case list size along an infinite sequence of block lengths. It does not give an explicit bound on the list size in terms of $t$ or allow a prescribed list size $\ell$.
For alphabets of size $q>2$, Zhou~\cite{Zhou2020} gave codes for two deletions with list size two and redundancy $6\log n+O_q(\log\log n)$ bits.
Liu, Tjuawinata, and Xing~\cite{LTX2024} reduced the leading coefficient to four for list size two and to three for list size four. Wachter-Zeh~\cite{WZ2018} and Banerjee, Con, Wachter-Zeh, and Yaakobi~\cite{BCWY2026} studied the list-decoding performance of Varshamov--Tenengolts (VT) codes for a fixed number of insertions and deletions. Binary VT codes have asymptotically optimal redundancy for correcting a single insertion or deletion.

For deletions alone, Levenshtein's packing argument~\cite{Lev1966}, allowing each received word to occur in at most $\ell$ deletion balls, gives the lower bound $t\log n-\log\ell-O_t(1)$ in~\Cref{prop:benchmarks}.
Let $r^{\rm del}_{t,\ell}(n)$ denote the minimum redundancy of a binary code of block length $n$ that is list-decodable from $t$ deletions with list size at most $\ell$. Lin~\cite{Lin2026} showed that for fixed $t$ and $1\le\ell\le n^t$, we have
\begin{equation}\label{eq:lin-upper-bound}
 r^{\rm del}_{t,\ell}(n)\le t\left(1+\frac1\ell\right)\log n-\log\ell-\frac{\log\log n}{\ell}+O_t(1).
\end{equation}
For fixed $\ell$, our construction achieves the same leading term $t(1+1/\ell)\log n$ as Lin's bound. For deletions alone, his existential bound saves an additional $(\log\log n)/\ell$ bits over the upper bound in~\Cref{prop:benchmarks}, up to an additive constant.

\paragraph{List decoding from a constant fraction of insertions and deletions.}
Suppose that the adversary may insert up to $\gamma n$ bits and delete up to $\delta n$ bits.
Guruswami, Haeupler, and Shahrasbi~\cite{GHS2021} showed that positive rate with polynomial list size is possible precisely when $\gamma+2\delta<1$.
For insertions alone, Hayashi and Yasunaga~\cite{HY2020} used a Johnson-type bound on the list size to obtain positive rate for every $\gamma<1/\sqrt{2}$.
Their Johnson-type bound was subsequently strengthened in~\cite{LTX2023,Yang2026}.
For deletions alone, Guruswami and Wang~\cite{GW2015} obtained positive rate for every $\delta<1/2$.
The threshold $1/2$ can be seen directly.
Every binary word of length $n$ contains either $0^{\lceil n/2\rceil}$ or $1^{\lceil n/2\rceil}$ as a subsequence.
Thus, after $\lfloor n/2\rfloor$ deletions, one of these two received words gives a list containing at least half the code.

Con, Doron, and Ribeiro~\cite{CDR2026} determined the binary list-decoding capacity for insertions alone. For an insertion fraction $0\le\gamma\le1$, it is
\[
 (1+\gamma)\left(1-h\left(\frac{\gamma}{1+\gamma}\right)\right),
\]
where $h$ denotes the binary entropy function.
For deletions, uniformly random codes achieve rates arbitrarily close to $1-h(\delta)$ for $0\le\delta<1/2$~\cite{GW2015,HSS2018}, and the upper bound of~\cite{CDR2026} gives capacity $1-h(\delta)+o(\delta)$ as $\delta\to0$.
Kiah, Wei, and Zeng~\cite{KWZ2026} obtained improved achievable rates for insertion-deletion codes with prescribed constant list sizes.
In these results the fraction of errors is fixed as $n$ grows, whereas Theorem~\ref{thm:main} fixes the number of errors.

For any fixed $\gamma\ge0$, $0\le\delta<1$, and $0<\varepsilon<1-\delta$, Haeupler, Shahrasbi, and Sudan~\cite[Theorem~1]{HSS2018} used synchronization strings to construct codes of rate at least $1-\delta-\varepsilon$ that can be efficiently list-decoded from up to $\gamma n$ insertions and $\delta n$ deletions.
The alphabet size is $O_{\gamma,\varepsilon}(1)$.
In particular, the achievable rate is independent of the insertion fraction $\gamma$.
Liu, Tjuawinata, and Xing~\cite{LTX2021} studied random insertion-deletion codes under list decoding and used concatenation to derive efficient constructions over small alphabets.

\paragraph{Unique decoding from a fixed number of edits.}
Following earlier work on two-deletion codes~\cite{GS2019,SRB2020}, Guruswami and H{\aa}stad~\cite{GH2021} achieved redundancy $4\log n+O(\log\log n)$.
For general fixed $t\ge2$, Brakensiek, Guruswami, and Zbarsky~\cite{BGZ2018} gave efficiently encodable and decodable codes correcting $t$ deletions with redundancy $O(t^2\log t\log n)$.
Sima and Bruck~\cite{SB2021} gave an explicit bound of $8t\log n+o(\log n)$.
Sima, Gabrys, and Bruck~\cite{SGB2020} obtained systematic codes with redundancy $4t\log n+o(\log n)$ by compressing a syndrome that distinguishes a word from its confusable neighbors.
Song, Polyanskii, Cai, and He~\cite{SPCH2022} used a single-deletion code as a first encoding step to reduce the redundancy to $(4t-1)\log n+o(\log n)$ while preserving systematic encoding.
For any combination of at most $t$ insertions, deletions, and substitutions, Li, Gabrys, and Farnoud~\cite{LGF2026} obtained redundancy $4t\log n+O_t(\log\log n)$.
Three concurrent works recently matched the leading term of the classical Gilbert--Varshamov (GV) bound for unique decoding from edits.
Bui, Wang, Hagiwara, and Vu~\cite{BWHV2026} and Xie and Chen~\cite{XC2026} gave efficient constructions correcting $t$ edits with redundancy $2t\log n+O_t(\log\log n)$.
Gabrys, Singhvi, and Yaakobi~\cite{Companion2026} achieved redundancy $2t\log n+O_t(1)$.
In this work, we generalize their construction to list decoding.
For comparison, En~Gad~\cite{EG2026} showed that for every fixed $t\ge2$, there exist binary codes correcting $t$ edits with redundancy $(2t-1)\log n+O_t(\log\log n)$.

\subsection{Oblivious deletions}\label{sec:oblivious}
An oblivious adversary may know the message but chooses the positions to delete independently of the encoder's private randomness.
For every message and deletion pattern, the decoder must recover the message with probability at least $1-\eta$.
\begin{definition}[Oblivious deletion code]\label{def:stoch-codes-del}
A stochastic code with randomized encoder $\enc$ and deterministic decoder $\dec$ is a \emph{$t$-oblivious deletion code with error $\eta$} if, for every message $m$ and every pattern $\tau$ of at most $t$ deletions,
\[
 \Pr\bigl[\dec(\tau(\enc(m)))\ne m\bigr]\le\eta.
\]
The probability is over the encoder's private randomness.
\end{definition}

Guruswami and Li~\cite{GL2020} showed that positive-rate binary codes exist for every fixed fraction of oblivious deletions below one.
For a fixed number $t$ of deletions, Con and Li~\cite{con2026oblivious} showed how to turn a list-decodable deletion code into an oblivious deletion code by appending a randomized hash of the encoded word.
They applied their reduction to the code of Guruswami and H{\aa}stad~\cite{GH2021} to obtain redundancy $3\log n+O(\log\log n)$ for two oblivious deletions and constant error probability.
We use their reduction in the following form.

\begin{theorem}[{Theorem 1.7~\cite{con2026oblivious}}]\label{thm:oblivious-reduction}
Let $0<\eta<1$. Suppose that a binary code of block length $n$ is $(t,\ell)$-list-decodable from deletions, with redundancy $r_{\rm list}(n)$, encoding time $T_{\enc}$, and list-decoding time $T_{\dec}$.
By appending $O_t(\log(\ell/\eta)+\log\log n)$ bits to its codewords, one obtains a $t$-oblivious deletion code with error at most $\eta$ and redundancy at most
\[
 r_{\rm list}(n)+O_t(\log(\ell/\eta)+\log\log n).
\]
The additional deterministic construction time is $\widetilde O((t\ell/\eta)\log^2 n)$.
Encoding takes time $T_{\enc}+\widetilde O_{t,\eta}(n)$ and decoding takes time $T_{\dec}+\ell T_{\enc}+\widetilde O_{t,\eta}(\ell n)$.
Here $\widetilde O$ suppresses polylogarithmic factors.
\end{theorem}

Combining this reduction with Theorem~\ref{thm:main}, and setting $\ell=\lceil t/\delta\rceil$, gives the following corollary.
\begin{corollary}\label{cor:oblivious}
Fix an integer $t\ge2$, $\delta>0$, and $0<\eta<1$.
There is a family of binary oblivious $t$-deletion codes of increasing block length $N$ with failure probability at most $\eta$ and redundancy at most
\[
 (t+\delta)\log N+O_{t,\delta,\eta}(\log\log N).
\]
The code can be constructed deterministically in $O_{t,\delta,\eta}(N^{3t(\lceil t/\delta\rceil+1)+1})$ time.
Stochastic encoding and deterministic decoding each take $O_{t,\delta,\eta}(N^{3t(\lceil t/\delta\rceil+1)+2})$ time.
\end{corollary}

Con and Li~\cite{con2026oblivious} gave a deterministic construction whose redundancy is at most $2t\log N+O_{t,\eta}((\log\log N)^2)$.
For any $0<\delta<t$, Corollary~\ref{cor:oblivious} improves the coefficient of $\log N$ from $2t$ to $t+\delta$. For every fixed $0<\eta<1/2$, taking $\delta$ arbitrarily small brings this coefficient as close as desired to $t$, the leading coefficient in the redundancy lower bound of Con and Li~\cite[Proposition~1.2]{con2026oblivious}.

\subsection{AI disclosure}
The results presented in this paper were obtained by OpenAI's ChatGPT Astra 6 and Astra 6.2.
The authors initially provided ChatGPT with the unique-decoding construction of Gabrys, Singhvi, and Yaakobi~\cite{Companion2026} and asked it to construct a $(t,\ell)$-list-decodable code by combining $\ell$ syndrome classes.
This idea was also used by Lin~\cite{Lin2026} for the single-deletion case (see~\Cref{rem:single-edit}).
However, taking the union of $\ell$ such codes saves at most $\log\ell$ bits of redundancy, leaving the leading term $2t\log n$ unchanged for fixed $\ell$.

In subsequent prompts, the authors explicitly asked ChatGPT to construct list-decodable codes whose redundancy matches the existential bound.
In response, ChatGPT proposed assigning labels to syndromes and combining syndrome classes that share a common label.
The authors wrote up the construction and streamlined the presentation of the proofs.
The authors independently verified and simplified the proofs and take full responsibility for the contents of this paper.

\section{Proof overview}\label{sec:construction-overview}

Our construction generalizes the unique-decoding construction of Gabrys, Singhvi, and Yaakobi~\cite{Companion2026}.
If two distinct words of length $n$ can give the same received word after at most $t$ edits to each, we call them \emph{$t$-edit confusable}, or simply \emph{confusable}.
Gabrys, Singhvi, and Yaakobi choose a binary matrix $H$ with $2t\log n+O_t(1)$ rows such that at least half of all words have a different syndrome from every confusable word.
They choose one syndrome $a$ and encode into the class $D_{H,a}=\{x\in\Ftwo^n:Hx=a\}$, keeping only words with this property.
Given a received word, the decoder enumerates the length-$n$ candidates within $t$ edits and looks for the one with syndrome $a$.

As in Remark~\ref{rem:single-edit}, the union of any collection of at most $\ell$ extended VT classes is $(1,\ell)$-list-decodable, since each class contributes at most one candidate for any received word.
For $t\ge2$, we use the row-by-row method of Gabrys, Singhvi, and Yaakobi~\cite{Companion2026} to construct $H$ and draw codewords from a disjoint union of its syndrome classes.
To specify which classes to combine, we use a map $g$ that assigns each syndrome $a$ a $b$-bit label $g(a)$.
For each label $\beta$, the union of the classes $D_{H,a}$ with $g(a)=\beta$ consists of the words $x$ with $g(Hx)=\beta$.
Since $H$ has $2t\log n+O_t(1)$ rows, there are only $O_t(n^{2t})$ syndromes to label.

Fix any list of $\ell+1$ words that can give the same received word and have pairwise distinct syndromes.
If we choose the syndrome labels independently and uniformly, the probability that all $\ell+1$ labels agree is $2^{-b\ell}$.
We discard each word that shares its syndrome with a confusable word or belongs to such a list whose labels all agree.
We show that we can choose $H$ and $g$ so that at least $2^{n-1}$ words remain.
By averaging over the $2^b$ labels, there exists a label $\beta$ for which the remaining words with that label form a $(t,\ell)$-list-decodable code of size at least $2^{n-b-1}$.
We now outline how to construct $H$, $g$, and $\beta$ deterministically in polynomial time for fixed $t$ and $\ell$.

\paragraph{Choosing the matrix $H$.}
Gabrys, Singhvi, and Yaakobi~\cite{Companion2026} bound the number of surviving bad pairs by $2^{n-1}$. We take enough rows to bring this bound down to $2^{n-2}$.
The main observation is that a fixed pattern of edits acts on $x$ as an affine map.
Let $\sigma$ specify at most $t$ edits from $x$ to a received word $y$ and at most $t$ further edits from $y$ to a word $f_\sigma(x)$ of length $n$.
Once the edits, their positions, and the inserted bits are fixed, each bit of $f_\sigma(x)$ is a bit of $x$, its complement, or a constant.

We construct $H$ one row at a time.
Call a pair $(x,\sigma)$ \emph{bad} if $f_\sigma(x)\ne x$ and the rows chosen so far give the two words the same syndrome.
A random next row gives them different syndrome bits with probability $1/2$, so it halves the number of bad pairs in expectation.
To choose the row deterministically, we fix its entries one bit at a time, taking the value that minimizes the expected number of pairs that remain bad.
For fixed $\sigma$, asking that $x$ and $f_\sigma(x)$ agree on specified coordinates or give the same parity under a fixed row amounts to imposing affine equations on $x$.
Gaussian elimination therefore lets us compute each conditional expectation, excluding the solutions with $f_\sigma(x)=x$.
There are $O_t(n^{2t})$ patterns $\sigma$, so $2t\log n+O_t(1)$ rows suffice to leave at most $2^{n-2}$ bad pairs.

\paragraph{Choosing the map $g$.}
Fix a word $x$.
To describe $\ell$ other words that could give the same received word, choose a sequence of at most $t$ edits taking $x$ to $y$, then choose $\ell$ distinct sequences of at most $t$ edits taking $y$ back to length $n$.
Call this choice a \emph{list pattern} $\theta$.
We call $(x,\theta)$ bad if the $\ell$ resulting words and $x$ have pairwise distinct syndromes with the same label.
We discard $x$ if such a pattern exists.

Let $\Theta$ be the set of list patterns.
There are $O_t(n^t)$ choices for each of the $\ell+1$ edit sequences.
Since the $\ell$ edit scripts taking $y$ back to length $n$ are distinct and their order is immaterial, we divide the number of ordered choices by $\ell!$ to obtain $|\Theta|$. 
If we assign independent uniform $b$-bit labels to the syndromes, then $\ell+1$ distinct syndromes receive the same label with probability $2^{-b\ell}$.
There are $2^n|\Theta|$ choices of $(x,\theta)$, so the expected number of bad pairs is at most $2^n|\Theta|2^{-b\ell}$.
Taking $b=\lceil\log(4|\Theta|)/\ell\rceil$ makes this at most $2^{n-2}$.

We assign the labels one syndrome at a time.
For the next syndrome $a$, let $E(c)$ be the expected number of bad pairs $(x,\theta)$ if we set $g(a)=c$, keep the earlier labels fixed, and choose the remaining labels independently and uniformly.
To compute $E(c)$, we group the pairs by the tuple of syndromes they produce.
For a fixed pattern $\theta$, prescribing this tuple gives affine equations in $x$, so Gaussian elimination lets us count the pairs in each group.
We sum over tuples of distinct syndromes, multiplying each group's size by the probability that all its labels agree.
The average of $E(c)$ over the $2^b$ possible values of $c$ is the current expectation.
We therefore set $g(a)$ to the first $c$ in lexicographic order for which $E(c)$ is at most this average.

\paragraph{Choosing $\beta$ and indexing the codewords.}
For each label $\beta$, we first determine how many words $x$ satisfy $g(Hx)=\beta$.
We then subtract the number of bad pairs $(x,\sigma)$ and $(x,\theta)$ involving these words.
Several patterns may rule out the same word, so the difference is a lower bound on the number of words we can keep.
By the construction of $H$ and $g$, each type of bad pair contributes at most $2^{n-2}$ over all words.
By averaging over the $2^b$ labels, there exists a label for which this lower bound is at least $2^{n-b-1}$.
We evaluate the lower bound for all $2^b$ labels and choose one attaining the maximum.

We now restrict attention to words extending a given prefix $p$.
Fixing the prefix adds affine equations on $x$, so we can still compute the lower bound efficiently.
The bounds for $p0$ and $p1$ add to the bound for $p$.
This lets us encode an $(n-b-1)$-bit message one bit at a time, as in enumerative coding~\cite{Cover1973,OR2000,OR2007}.
We view the message as an index $r$, take $q$ to be the larger of zero and the bound for $p0$, and append $0$ when $r<q$.
Otherwise we append $1$ and subtract $q$ from $r$.
At length $n$, a positive bound equals one and means the word can be kept.
The redundancy is $b+1$, which is at most $t(1+1/\ell)\log n-\log\ell+O_t(1)$ by the bound on $|\Theta|$.

Given a received word $y$, we enumerate the length-$n$ words within $t$ edits of $y$ that have the label $\beta$.
If they have more than $\ell$ distinct syndromes, each of these words has a bad list pattern and we return the empty list.
Otherwise, we discard every candidate that shares its syndrome with another candidate.
For each remaining word, we compute its candidate message index.
We return the word and its index if the index lies in the message range and encoding it gives back the word.

Section~\ref{sec:preliminaries} gives a sufficient condition for list decoding.
In Section~\ref{sec:affine-counting}, we use affine systems to compute the number of patterns that violate this condition.
In Section~\ref{sec:construction}, we choose $H$, $g$, and $\beta$, give the encoding and decoding algorithms, and analyze their running times.
We prove Theorem~\ref{thm:main} in Section~\ref{sec:complexity}.

\section{Edit patterns and a condition for list decoding}\label{sec:preliminaries}

For completeness, we recall the affine description of confusable pairs from~\cite{Companion2026}. We then extend this description to lists of words with a common received word.

\subsection{Notation and edit scripts}\label{sec:affine-model}

We identify binary words with vectors over $\F_2$ and take vector sums, matrix products, and inner products over $\F_2$.
We write $|x|$ for the length of a binary word and $\varepsilon$ for the empty word.
For $i\le j$, let $x_{i:j}=x_i x_{i+1}\cdots x_j$.
We denote the concatenation of two words $x$ and $y$ by $x\circ y$.
For a nonnegative integer $s$, we use $[s]=\{1,\ldots,s\}$, with the convention that $[0]=\varnothing$.

An \emph{edit script} $A=(e_1,\ldots,e_j)$ consists of $0\le j\le t$ edits applied in order. Each edit refers to the word obtained after the preceding edits.
If the current word is $u=u_1\cdots u_s$, a deletion at position $i\in[s]$ removes $u_i$, and a substitution at position $i\in[s]$ replaces $u_i$ by $1-u_i$.
An insertion specifies a bit $b\in\Ftwo$ and an index $0\le i\le s$. It inserts $b$ after the first $i$ bits of $u$, so $i=0$ inserts at the beginning and $i=s$ at the end.
For an edit script $A$ and a string $x$, we write $A(x)$ for its output on $x$.
For the empty script, $A(x)=x$.

For each integer $n'$ with $n-t\le n'\le n+t$, let $\mathcal A_{n'}$ be the family of all edit scripts from strings of length $n$ to strings of length $n'$.
Each $A\in\mathcal A_{n'}$ defines a map $A:\Ftwo^n\to\Ftwo^{n'}$.
Each script starting at length $n$ belongs to exactly one such family, since its output length is $n$ plus its number of insertions minus its number of deletions.
Let $\mathcal B_{n'}$ be the family of all edit scripts from length $n'$ to length $n$. For a received word $y\in\Ftwo^{n'}$, the words $B(y)$ with $B\in\mathcal B_{n'}$ are precisely the length-$n$ words within $t$ edits of $y$.

\begin{definition}[Pair pattern]
Let $n-t\le n'\le n+t$. A \emph{pair pattern} $\sigma=(A,B)\in\mathcal A_{n'}\times\mathcal B_{n'}$ consists of a script $A$ taking a word $x\in\Ftwo^n$ to a received word $y\in\Ftwo^{n'}$ and a script $B$ taking $y$ back to a word of length $n$.
We denote the family of pair patterns by
\[
 \Sigma=\bigcup_{n'=n-t}^{n+t}\bigl(\mathcal A_{n'}\times\mathcal B_{n'}\bigr).
\]
\end{definition}

\begin{definition}[Output map and difference map]
For a pair pattern $\sigma=(A,B)$, we define its \emph{output map} as
\begin{align*}
    f_\sigma: \Ftwo^n&\to \Ftwo^n \\
    x &\mapsto B(A(x)).
\end{align*}
Also, we define its \emph{difference map} as
\begin{align*}
    d_\sigma: \Ftwo^n&\to \Ftwo^n \\
    x &\mapsto x + f_\sigma(x).
\end{align*}
\end{definition}

We next show how to compute affine representations of the output and difference maps of a pair pattern.

\begin{claim}\label{clm:affine-maps}
For every pair pattern $\sigma\in\Sigma$, the maps $f_\sigma,d_\sigma$ are affine.
Given $\sigma$, we can compute their matrices and constant vectors in $O_t(n^2)$ time.
\end{claim}
\begin{proof}
Fix $\sigma=(A,B)$. Starting with the formal variables $x_1,\ldots,x_n$, we apply the edits of $A$ followed by those of $B$.
A deletion removes the corresponding entry, an insertion places the specified bit at the prescribed position, and a substitution adds $1$ to the corresponding entry over $\Ftwo$.
Thus, at every step, each entry is either $x_j+c$ for some $j\in[n]$ and $c\in\Ftwo$, or a constant $c\in\Ftwo$.

Let $I_n$ be the $n\times n$ identity matrix. We construct $A_\sigma\in\F_2^{n\times n}$ and $b_\sigma\in\F_2^n$ from the resulting entries.
If the $i$th output entry is $x_j+c$, we set the $i$th row of $A_\sigma$ to the $j$th row of $I_n$. If it is the constant $c$, we set this row to zero.
In both cases, we set $(b_\sigma)_i=c$. Thus,
\[
 f_\sigma(x)=A_\sigma x+b_\sigma.
\]
Consequently,
\[
 d_\sigma(x)=(I_n+A_\sigma)x+b_\sigma.
\]
There are at most $2t$ edits, each of which shifts at most $n+2t$ entries. Writing the two matrices and constant vectors takes $O(n^2)$ time, so the total running time is $O_t(n^2)$.
\end{proof}

The words $x$ and $f_\sigma(x)$ are both within $t$ edits of $A(x)$. They are distinct precisely when $d_\sigma(x)\ne0$.
Conversely, if $x$ and $x'$ are confusable, choose a script $A$ taking $x$ to a common received word $y$ and a script $B$ taking $y$ to $x'$, each using at most $t$ edits. Then $f_{(A,B)}(x)=x'$.

Fix an order on the three edit types. We order scripts lexicographically by their successive edits, comparing the type, then the index, and then the inserted bit if the edit is an insertion.

\begin{definition}[List pattern]
Let $n-t\le n'\le n+t$. A \emph{list pattern} $\theta=(A,B_1,\ldots,B_\ell)$ consists of a script $A\in\mathcal A_{n'}$ taking a word $x\in\Ftwo^n$ to a received word $y\in\Ftwo^{n'}$ and $\ell$ distinct scripts $B_1<\cdots<B_\ell$ in $\mathcal B_{n'}$, each taking $y$ back to a word of length $n$.
We denote the family of list patterns by
\[
 \Theta=\bigcup_{n'=n-t}^{n+t}
 \left\{(A,B_1,\ldots,B_\ell)\in\mathcal A_{n'}\times\mathcal B_{n'}^\ell : B_1<\cdots<B_\ell\right\}.
\]
\end{definition}

\begin{definition}[List output maps]
    For a list pattern $\theta=(A,B_1,\ldots,B_\ell)$, and for each $i\in[\ell]$, define
    \[
     f_{\theta,i}(x)\triangleq f_{(A,B_i)}(x)=B_i(A(x)).
    \]
\end{definition}
By~\Cref{clm:affine-maps}, each map $f_{\theta,i}$ is affine. A \emph{forbidden list} consists of $\ell+1$ distinct words in $\F_2^n$ with a common received word within $t$ edits of each of them.
Given one word in a forbidden list, we can describe the other $\ell$ words by a single list pattern.
\begin{lemma}\label{lem:coverage}
Let $x_0,\ldots,x_\ell\in\Ftwo^n$ be distinct words.
There exists a word $y$ such that $d_{\rm E}(x_i,y)\le t$ for all $0\leq i\leq\ell$ if and only if there exists a list pattern $\theta\in\Theta$ such that
\[
 \{f_{\theta,i}(x_0):i\in[\ell]\}=\{x_1,\ldots,x_\ell\}.
\]
\end{lemma}
\begin{proof}
Suppose first that $y$ satisfies $d_{\rm E}(x_i,y)\le t$ for every $0\le i\le\ell$.
For each $0\le i\le\ell$, choose a script $A_i$ of at most $t$ edits taking $x_i$ to $y$.
Set $A=A_0$, so that $A(x_0)=y$.
For each $i\in[\ell]$, reverse $A_i$, reinserting each deleted bit. This gives a script $B_i\in\mathcal B_{|y|}$ satisfying $B_i(y)=x_i$.
Since $x_1,\ldots,x_\ell$ are distinct, these scripts are distinct.
Arrange them in increasing order to obtain a pattern $\theta\in\Theta$.
Then
\[
 \{f_{\theta,i}(x_0):i\in[\ell]\}=\{x_1,\ldots,x_\ell\}.
\]

Conversely, suppose that $\theta=(A,B_1,\ldots,B_\ell)\in\Theta$ satisfies this equality, and set $y=A(x_0)$.
Since $A$ has at most $t$ edits, we have $d_{\rm E}(x_0,y)\le t$.
For every $i\in[\ell]$, the identity $f_{\theta,i}(x_0)=B_i(y)$ gives $d_{\rm E}(f_{\theta,i}(x_0),y)\le t$.
The set equality therefore implies $d_{\rm E}(x_i,y)\le t$ for every $i\in[\ell]$.
\end{proof}

We conclude this subsection with upper bounds on the sizes of the sets of pair patterns and list patterns.
\begin{claim}\label{clm:pattern-counts}
$|\Sigma|\leq c_t^2 \cdot n^{2t}$ and $|\Theta|\le C_t^\ell \cdot \frac{n^{t(\ell+1)}}{\ell^\ell}$, where $c_t$ and $C_t$ are constants which depend only on $t$.
\end{claim}
\begin{proof}
For each $A\in\mathcal A_{n'}$, a pair uses one script from $\mathcal B_{n'}$ and a list uses an $\ell$-element subset.
As in the proof of~\Cref{prop:benchmarks}, we have $\sum_{n'=n-t}^{n+t}|\mathcal A_{n'}|\le c_t n^t$ and $|\mathcal B_{n'}|\le c_t n^t$ for every $n'$.
Thus $|\Sigma|=\sum_{n'=n-t}^{n+t}|\mathcal A_{n'}|\cdot|\mathcal B_{n'}|\le (c_t n^t)^2$ and
\[
 |\Theta|=\sum_{n'=n-t}^{n+t}|\mathcal A_{n'}|\binom{|\mathcal B_{n'}|}{\ell}
 \le c_t n^t\binom{c_t n^t}{\ell}
 \le c_t n^t\left(\frac{e c_t n^t}{\ell}\right)^\ell.
\]
Since $c_t^{\ell+1}\le c_t^{2\ell}$, the claim follows by taking $C_t=e c_t^2$.
\end{proof}

\subsection{A sufficient condition for list decoding}\label{sec:list-patterns}

Let $m$ be a nonnegative integer to be chosen later, and fix a matrix $H\in\Ftwo^{m\times n}$.
The \emph{syndrome} of $x$ is $Hx$.
For each $a\in\Ftwo^m$, write
\[
 D_{H,a} \triangleq \{x\in\Ftwo^n:Hx=a\}.
\]

\begin{definition}[$x$-bad pair pattern]
For $x\in\Ftwo^n$, we say that a pair pattern $\sigma\in\Sigma$ is \emph{$x$-bad} (with respect to the fixed $H$) if $f_\sigma(x)\ne x$ and $Hf_\sigma(x)=Hx$.
Equivalently, $\sigma$ is $x$-bad if $d_\sigma(x)\ne0$ and $Hd_\sigma(x)=0$.
Define
\begin{equation}\label{eq:pair-witness}
 W_H^{\rm pair}(x)\triangleq
 \bigl|\{\sigma\in\Sigma: \sigma \textup{ is $x$-bad}\}\bigr|.
\end{equation}
\end{definition}

\paragraph{Remark.}
Gabrys, Singhvi, and Yaakobi~\cite{Companion2026} showed that, for a fixed syndrome $a$, the words $x\in D_{H,a}$ with $W_H^{\rm pair}(x)=0$ form a code that uniquely corrects $t$ edits.
Indeed, no such word is confusable with any other word in $D_{H,a}$.

For list decoding, we allow several syndrome classes to contribute codewords.
Let $b$ be a nonnegative integer to be chosen later, and fix a map $g:\Ftwo^m\to\Ftwo^b$.
We call $g(Hx)$ the \emph{label} of $x$.
For each $\beta\in\Ftwo^b$, define
\begin{equation}\label{eq:final-class}
 D_{H,g,\beta}
 \triangleq\{x\in\Ftwo^n:g(Hx)=\beta\} =\bigsqcup_{a\in g^{-1}(\beta)}D_{H,a}.
\end{equation}

If two words in a forbidden list have the same syndrome, each has a bad pair pattern. It remains to consider forbidden lists whose words have pairwise distinct syndromes and the same label.

\begin{definition}[$x$-bad list pattern]
For $x\in\Ftwo^n$ and $\theta\in\Theta$, we say that $\theta$ is \emph{$x$-bad} if $x,f_{\theta,1}(x),\ldots,f_{\theta,\ell}(x)$ are pairwise distinct with pairwise distinct syndromes, and $g$ is constant on
\[
 H x, Hf_{\theta,1}(x), \ldots, Hf_{\theta,\ell}(x).
\]
Define
\begin{equation}\label{eq:list-witness}
 W_{H,g}^{\rm list}(x)\triangleq
 \bigl|\{\theta\in\Theta:\theta\text{ is $x$-bad}\}\bigr|.
\end{equation}
\end{definition}

For each $x\in\Ftwo^n$, set
\[
 W_{H,g}(x)\triangleq W_H^{\rm pair}(x)+W_{H,g}^{\rm list}(x).
\]
The decoder uses the following characterization of $W_{H,g}(x)=0$ in terms of syndromes.
\begin{claim}\label{clm:zero-weight-syndromes}
Fix $x\in\Ftwo^n$. For each $y$ with $d_{\rm E}(x,y)\le t$, consider the words $z\in\Ftwo^n$ with $d_{\rm E}(z,y)\le t$.
Then $W_{H,g}(x)=0$ if and only if both of the following hold for every such $y$.
\begin{enumerate}
    \item Every such $z$ with $Hz=Hx$ satisfies $z=x$.
    \item Among the words $z$ with $Hz\ne Hx$ and $g(Hz)=g(Hx)$, there are at most $\ell-1$ distinct syndromes $Hz$.
\end{enumerate}
\end{claim}
\begin{proof}
The first condition fails for some $y$ precisely when a word $z\ne x$ with $Hz=Hx$ is confusable with $x$.
By Section~\ref{sec:affine-model}, this is equivalent to the existence of an $x$-bad pair pattern, that is, to $W_H^{\rm pair}(x)>0$.

Suppose that the second condition fails for some $y$, and fix a script $A\in\mathcal A_{|y|}$ with $A(x)=y$.
Choose $\ell$ of these distinct syndromes.
For each syndrome, choose a script in $\mathcal B_{|y|}$ whose output on $y$ has that syndrome.
These scripts are distinct because they give different syndromes. Arrange them in increasing order as $B_1<\cdots<B_\ell$.
Then $\theta=(A,B_1,\ldots,B_\ell)\in\Theta$, and the words $x,f_{\theta,1}(x),\ldots,f_{\theta,\ell}(x)$ have pairwise distinct syndromes and the same label. Hence $\theta$ is $x$-bad.
Conversely, if $\theta=(A,B_1,\ldots,B_\ell)$ is $x$-bad, then $Hf_{\theta,1}(x),\ldots,Hf_{\theta,\ell}(x)$ are $\ell$ distinct syndromes different from $Hx$, all with label $g(Hx)$. Thus the second condition fails for $y=A(x)$.
Since $W_{H,g}(x)=W_H^{\rm pair}(x)+W_{H,g}^{\rm list}(x)$, both conditions hold for every such $y$ exactly when $W_{H,g}(x)=0$.
\end{proof}

Given~\Cref{clm:zero-weight-syndromes}, we can define our list-decodable code.
\begin{proposition}\label{prop:list-bound}
For every choice of $H$, $g$, and $\beta$, the set
\begin{equation}\label{eq:zero-weight-class}
 C_{H,g,\beta}=\{x\in D_{H,g,\beta}:W_{H,g}(x)=0\}
\end{equation}
is $(t,\ell)$-list-decodable from edits.
\end{proposition}
\begin{proof}
Assume, towards a contradiction, that distinct words $x_0,\ldots,x_\ell\in C_{H,g,\beta}$ are all within $t$ edits of the same word $y$.
Since $W_{H,g}(x_i)=0$ for every $i$, Claim~\ref{clm:zero-weight-syndromes}(1) gives $Hx_i\ne Hx_j$ whenever $i\ne j$.

Thus $Hx_1,\ldots,Hx_\ell$ are $\ell$ distinct syndromes different from $Hx_0$, all with label $\beta$.
Claim~\ref{clm:zero-weight-syndromes}(2), applied to $x_0$ and $y$, allows at most $\ell-1$ such syndromes, a contradiction.
\end{proof}

\section{Evaluating the number of bad patterns by affine systems}\label{sec:affine-counting}

Given $H$, $g$, and a label $\beta$, we show how to efficiently compute a lower bound on $|C_{H,g,\beta}|$. To this end, we count bad pair and list patterns by solving systems of affine equations over $\mathbb F_2$. We start by recalling some facts about affine systems.

\subsection{The number of solutions to an affine system}

We denote the number of binary solutions to an affine system by $\mathsf N(\cdot)$. We start with the following fact.

\begin{fact}[{\cite[Chapter~18, introduction and Section~18.1.1]{MM2009}}]\label{clm:gaussian-count}
For every affine system $Cx=a$ in $n$ variables over $\Ftwo$,
\begin{equation}\label{eq:gaussian-count}
 \mathsf N(Cx=a)=
 \begin{cases}
 2^{n-\operatorname{rank}C},&\text{if the system is consistent},\\
 0,&\text{otherwise}.
 \end{cases}
\end{equation}
Moreover, if $C$ has $O(n)$ rows, Gaussian elimination computes $\mathsf N(Cx=a)$ deterministically in $O(n^3)$ time.
\end{fact}

We will often need the number of solutions to $F(x)=a$ on a fixed affine set for several values of $a$. 
\begin{lemma}\label{lem:fibers}
Let $E$ be a system of affine equations in $n$ variables over $\Ftwo$, and let $F:\Ftwo^n\to\Ftwo^h$ be an affine map.
Write $F(x)=Mx+c$, where $M\in\Ftwo^{h\times n}$ and $c\in\Ftwo^h$.
If $E$ is inconsistent, then $\mathsf N(E,F(x)=a)=0$ for every $a\in\Ftwo^h$.
Otherwise, write its solution set as $x_0+V$.
Then, for every $a\in\Ftwo^h$,
\[
 \mathsf N(E,F(x)=a)=
 \begin{cases}
 2^{\dim V-\dim(MV)},&a\in F(x_0)+MV,\\
 0,&\text{otherwise}.
 \end{cases}
\]
\end{lemma}
\begin{proof}
If $E$ is inconsistent, it has no solutions, so $\mathsf N(E,F(x)=a)=0$ for every $a$.
Otherwise, let $x_0+V$ be its solution set.
For every $v\in V$,
\[
 F(x_0+v)=M(x_0+v)+c=F(x_0)+Mv.
\]
Thus $F(x)=a$ has no solution in $x_0+V$ when $a\notin F(x_0)+MV$.
If $a\in F(x_0)+MV$, choose $v_0\in V$ with $F(x_0+v_0)=a$.
Then $F(x_0+v)=a$ holds precisely when $M(v-v_0)=0$.
Thus the solution set is $x_0+v_0+(V\cap\ker M)$.
By rank--nullity applied to $v\mapsto Mv$ on $V$, there are $2^{\dim V-\dim(MV)}$ such solutions.
\end{proof}

The next claim gives the time needed to compute $\mathsf N(E,F(x)=a)$ for several values of $a$.
\begin{claim}\label{clm:pair-fiber-complexity}
Let $E$ be a system of $O(n)$ affine equations in $n$ variables.
Let $F:\Ftwo^n\to\Ftwo^h$ be an affine map given by its matrix and constant vector, with $h=O(\log n)$.
Given a set $U\subseteq\Ftwo^h$, we can deterministically compute $\mathsf N(E,F(x)=a)$ for every $a\in U$ in total time $O(n^3+n|U|)$.
\end{claim}
\begin{proof}
Write $F(x)=Mx+c$ as in Lemma~\ref{lem:fibers}.
We first solve $E$ by Gaussian elimination. If $E$ is inconsistent, we return zero for every $a\in U$.
Otherwise, we write the solution set as $x_0+V$ and compute $F(x_0)$ and a basis of $V$.
We apply $M$ to the basis vectors and use Gaussian elimination to obtain a basis of $MV$ in echelon form.
These computations take $O(n^3)$ time and are common to all $a\in U$.

For each $a\in U$, we use the echelon basis to test whether $a-F(x_0)\in MV$.
This takes $O(h^2)$ time since we reduce $a-F(x_0)$ using at most $h$ vectors of length $h$.
By Lemma~\ref{lem:fibers}, we return $2^{\dim V-\dim(MV)}$ if $a-F(x_0)\in MV$ and zero otherwise.
Since $\mathsf N(E,F(x)=a)\le 2^n$, its binary representation has at most $n+1$ bits.
Thus, computing and writing $\mathsf N(E,F(x)=a)$ takes $O(h^2+n)=O(n)$ time per $a$, as $h=O(\log n)$.
The total running time is therefore $O(n^3+n|U|)$.
\end{proof}

\subsection{The number of bad pair and bad list patterns}\label{sec:list-counting}

For any set $S\subseteq\Ftwo^n$, let $W_H^{\rm pair}(S)\triangleq\sum_{x\in S}W_H^{\rm pair}(x)$.

\begin{claim}
\label{clm:pair-count}
For any affine set $S\subseteq\Ftwo^n$,
\begin{equation}\label{eq:pair-count}
 W_H^{\rm pair}(S)=\sum_{\sigma\in\Sigma}
 \left[\mathsf N(x\in S, Hd_\sigma(x)=0)
       -\mathsf N(x\in S, d_\sigma(x)=0)\right].
\end{equation}
\end{claim}
\begin{proof}
Fix $\sigma\in\Sigma$.
The pattern $\sigma$ is $x$-bad precisely when $Hd_\sigma(x)=0$ and $d_\sigma(x)\ne0$.
Every solution of $d_\sigma(x)=0$ also satisfies $Hd_\sigma(x)=0$.
Thus the summand for $\sigma$ in~\Cref{clm:pair-count} equals $|\{x\in S:\sigma\text{ is $x$-bad}\}|$.
By Claim~\ref{clm:affine-maps}, $d_\sigma$ is affine, so each system on the right is affine.
\end{proof}

For a set $S\subseteq\Ftwo^n$, define $W_{H,g}^{\rm list}(S)\triangleq\sum_{x\in S}W_{H,g}^{\rm list}(x)$.
To compute the number of bad list patterns for an affine set $S\subseteq\Ftwo^n$, we first fix an ordered tuple $\mathbf a=(a_0,\ldots,a_\ell)$ of pairwise distinct elements of $\Ftwo^m$, and then count the pairs $(x,\theta)\in S\times\Theta$ such that $x$ and the words of the corresponding list have syndromes $a_0,\ldots,a_\ell$, in this order. Formally, we define

\begin{equation}\label{eq:label-tuple-count}
 T_H(S;\mathbf a)\triangleq\sum_{\theta\in\Theta}
 \mathsf N\bigl(x\in S, Hx=a_0, Hf_{\theta,i}(x)=a_i\text{ for }i\in[\ell]\bigr).
\end{equation}

To compute $W_{H,g}^{\rm list}(S)$, we sum $T_H(S;\mathbf a)$ over the tuples $\mathbf a$ whose entries all receive the same label under $g$.
\begin{claim}\label{clm:list-count}
For every affine set $S\subseteq\Ftwo^n$,
\begin{equation}\label{eq:list-count}
 W_{H,g}^{\rm list}(S)=
 \sum_{\substack{a_0,\ldots,a_\ell\in\Ftwo^m\text{ distinct}\\
                 g(a_0)=\cdots=g(a_\ell)}}T_H(S;\mathbf a).
\end{equation}
\end{claim}
\begin{proof}
Fix $\theta\in\Theta$.
Each $x\in S$ determines exactly one tuple of syndromes,
\[
 (Hx,Hf_{\theta,1}(x),\ldots,Hf_{\theta,\ell}(x)).
\]
The pattern $\theta$ is $x$-bad precisely when these syndromes are pairwise distinct and their labels under $g$ agree.
For each fixed tuple with these properties, the number of such $x$ is the corresponding summand in~\eqref{eq:label-tuple-count}.
Summing over all $\theta\in\Theta$ and all such tuples proves the identity in~\Cref{clm:list-count}.
\end{proof}

For $S\subseteq\Ftwo^n$, define $W_{H,g}(S)\triangleq\sum_{x\in S}W_{H,g}(x)$ and $L_{H,g}(S)\triangleq |S|-W_{H,g}(S)$.
Each $x\in S$ with $W_{H,g}(x)\ne0$ contributes at least one to $W_{H,g}(S)$, so $L_{H,g}(S)$ is a lower bound on the number of words $x\in S$ with $W_{H,g}(x)=0$.
To choose a label $\beta$, we evaluate this bound on $S\cap D_{H,g,\beta}$. Only syndromes in $g^{-1}(\beta)$ enter the formula.

\begin{claim}\label{clm:class-count}
For every affine set $S\subseteq\Ftwo^n$ and every $\beta\in\Ftwo^b$,
\begin{align}
 L_{H,g}(S\cap D_{H,g,\beta})
 =\sum_{a\in g^{-1}(\beta)}
   \bigl[|S\cap D_{H,a}|-W_H^{\rm pair}(S\cap D_{H,a})\bigr]\notag
 -\sum_{\substack{a_0,\ldots,a_\ell\in g^{-1}(\beta)\\
                          a_0,\ldots,a_\ell\text{ distinct}}}T_H(S;\mathbf a).
 \label{eq:class-count}
\end{align}
\end{claim}
\begin{proof}
By definition,
\[
 \begin{aligned}
 L_{H,g}(S\cap D_{H,g,\beta})
 =|S\cap D_{H,g,\beta}|-W_H^{\rm pair}(S\cap D_{H,g,\beta})
 -W_{H,g}^{\rm list}(S\cap D_{H,g,\beta}).
 \end{aligned}
\]
Since the sets $S\cap D_{H,a}$ for $a\in g^{-1}(\beta)$ partition $S\cap D_{H,g,\beta}$, summing $1-W_H^{\rm pair}(x)$ over these sets gives the sum over $a\in g^{-1}(\beta)$ in~\Cref{clm:class-count}.

To compute $W_{H,g}^{\rm list}(S\cap D_{H,g,\beta})$, fix $a\in g^{-1}(\beta)$ and apply Claim~\ref{clm:list-count} to the affine set $S\cap D_{H,a}$.
The affine systems defining $T_H(S\cap D_{H,a};\mathbf a)$ contain both $Hx=a$ and $Hx=a_0$.
Hence $T_H(S\cap D_{H,a};\mathbf a)$ is zero if $a_0\ne a$ and equals $T_H(S;\mathbf a)$ if $a_0=a$.
When $a_0=a$, we have $g(a_0)=\beta$, so the condition $g(a_0)=\cdots=g(a_\ell)$ is equivalent to $a_i\in g^{-1}(\beta)$ for every $i\in[\ell]$.
Summing over $a\in g^{-1}(\beta)$ gives
\[
 W_{H,g}^{\rm list}(S\cap D_{H,g,\beta})
 =\sum_{\substack{a_0,\ldots,a_\ell\in g^{-1}(\beta)\\
                  a_0,\ldots,a_\ell\text{ distinct}}}T_H(S;\mathbf a).
                  \qedhere
\]
\end{proof}

Using \Cref{clm:pair-fiber-complexity}, the next claim establishes that each quantity introduced in this section: $T_H(S;\mathbf a)$, $W_H^{\rm pair}(S)$, $W_{H,g}^{\rm list}(S)$, and $L_{H,g}(S\cap D_{H,g,\beta})$, can be computed efficiently.

\begin{claim}\label{clm:counting-complexity}
Fix $t,\ell$, and assume $m,b=O_{t,\ell}(\log n)$.
Let $S$ be the solution set of a system of $O_{t,\ell}(n)$ affine equations in $n$ variables.
\begin{enumerate}[label=(\roman*)]
\item Given a set $U$ of ordered $(\ell+1)$-tuples of pairwise distinct syndromes in $\Ftwo^m$, we can deterministically compute $T_H(S;\mathbf a)$ for every $\mathbf a\in U$ in time $O_{t,\ell}\bigl(|\Theta|(n^3+n|U|)\bigr)$.
\item Given the table of $g$, we can deterministically compute $W_H^{\rm pair}(S)$, $W_{H,g}^{\rm list}(S)$, and $L_{H,g}(S\cap D_{H,g,\beta})$ for all $\beta\in\Ftwo^b$ in time
\[
 O_{t,\ell}\bigl(|\Sigma|(n^3+n2^m)+|\Theta|(n^3+n2^{m(\ell+1)})+n2^b\bigr).
\]
\end{enumerate}
\end{claim}
\begin{proof}
By~\Cref{clm:affine-maps}, we can compute the affine representations of the maps associated with each pair or list pattern in $O_{t,\ell}(n^2)$ time, which is absorbed by the $O_{t,\ell}(n^3)$ term per pattern.
For~(i), let $E$ be the system of affine equations whose solution set is $S$, and fix $\theta\in\Theta$.
Write the equations $Hx=a_0$ and $Hf_{\theta,i}(x)=a_i$ for $i\in[\ell]$ as $F_\theta(x)=\mathbf a$, where $\mathbf a=(a_0,\ldots,a_\ell)$ consists of $(\ell+1)m=O_{t,\ell}(\log n)$ bits.
To form $F_\theta$, we multiply $H$ by the matrix and constant vector of each $f_{\theta,i}$. This takes $O_{t,\ell}(n^3)$ time.
Since $E$ and $F_\theta$ are the same for every $\mathbf a\in U$, we apply~\Cref{clm:pair-fiber-complexity} once to compute $\mathsf N(E,F_\theta(x)=\mathbf a)$ for all $\mathbf a\in U$ in time $O_{t,\ell}(n^3+n|U|)$.

For each $\mathbf a\in U$, summing these values over $\theta\in\Theta$ gives $T_H(S;\mathbf a)$ by~\eqref{eq:label-tuple-count}.
Each sum is at most $2^n|\Theta|$ and thus has $O_{t,\ell}(n)$ bits.
Hence the $|U|$ additions for each $\theta\in\Theta$ take $O_{t,\ell}(n|U|)$ time, giving a total running time of $O_{t,\ell}(|\Theta|(n^3+n|U|))$.

For~(ii), we apply~\Cref{clm:pair-fiber-complexity} to $E$ with $F(x)=Hx$ to compute $|S\cap D_{H,a}|$ for all $a\in\Ftwo^m$.
For each $\sigma\in\Sigma$, we apply the same claim with $F(x)=Hx$ to both systems in~\Cref{clm:pair-count}.
Summing the differences over $\sigma\in\Sigma$ gives $W_H^{\rm pair}(S\cap D_{H,a})$ for every $a$, and summing over $a$ gives $W_H^{\rm pair}(S)$.

We now apply~(i) to the set $U$ of all ordered $(\ell+1)$-tuples of pairwise distinct syndromes, where $|U|\le 2^{m(\ell+1)}$.
By~\Cref{clm:list-count}, summing $T_H(S;\mathbf a)$ over the tuples for which $g(a_0)=\cdots=g(a_\ell)$ gives $W_{H,g}^{\rm list}(S)$.
For each $\beta\in\Ftwo^b$, we sum $|S\cap D_{H,a}|-W_H^{\rm pair}(S\cap D_{H,a})$ over all $a$ with $g(a)=\beta$ and subtract $T_H(S;\mathbf a)$ for each tuple with $g(a_0)=\cdots=g(a_\ell)=\beta$.
By~\Cref{clm:class-count}, this gives $L_{H,g}(S\cap D_{H,g,\beta})$.

For the pair patterns, we apply~\Cref{clm:pair-fiber-complexity} once to $E$ and twice for each $\sigma\in\Sigma$. Each application takes $O_{t,\ell}(n^3+n2^m)$ time for all $2^m$ syndromes.
By~(i), computing $T_H(S;\mathbf a)$ for all $\mathbf a\in U$ takes $O_{t,\ell}(|\Theta|(n^3+n|U|))$ time.
Each syndrome and each tuple contributes to $L_{H,g}(S\cap D_{H,g,\beta})$ for at most one $\beta$.
Since all intermediate integers have $O_{t,\ell}(n)$ bits, computing all $2^b$ values takes $O_{t,\ell}(n(2^m+|U|+2^b))$ additional time.
\end{proof}

\section{The construction}\label{sec:construction}

The encoder and decoder share $H$, $g$, and $\beta$, which depend only on $(n,t,\ell)$.
We first choose $H$ and $g$ so that each of $W_H^{\rm pair}(\Ftwo^n)$ and $W_{H,g}^{\rm list}(\Ftwo^n)$ is at most $2^{n-2}$.
We then choose a label $\beta$ for which $L_{H,g}(D_{H,g,\beta})\ge 2^{n-b-1}$.
Throughout the construction, we assume $n\ge\max\{2t,\ell\}$ and break ties by taking the first choice in lexicographic order.

\subsection{Choosing the matrix \texorpdfstring{$H$}{H}}\label{sec:hash-selection}

We select the matrix $H$ using the same procedure as in \cite{Companion2026}, which we describe here as well for completeness.
We construct the rows of $H$ one at a time.
Let $H_k$ consist of the first $k$ rows already chosen. At this step, we use $H_k$ to compute syndromes.
For $0\le j\le n$ and $\alpha\in\Ftwo^j$, choose a row $h\in\Ftwo^n$ whose first $j$ coordinates equal $\alpha$ and whose remaining coordinates are independent and uniform.

Let $E_{H_k}(\alpha)$ denote the expected number of pairs $(x,\sigma)\in\Ftwo^n\times\Sigma$ for which $\sigma$ remains $x$-bad after we append $h$ to $H_k$.
Define
\begin{align*}
 Z_j&=\sum_{\sigma\in\Sigma}
 \bigl|\{x\in\Ftwo^n:\sigma\text{ is $x$-bad},
                   d_\sigma(x)_{j+1:n}=0\}\bigr|,\\
 Z_j^0(\alpha)&=\sum_{\sigma\in\Sigma}
 \bigl|\{x\in\Ftwo^n:\sigma\text{ is $x$-bad},
                   d_\sigma(x)_{j+1:n}=0,
                   \ip{\alpha}{d_\sigma(x)_{1:j}}=0\}\bigr|.
\end{align*}

Here $Z_j$ is the number of bad pairs $(x,\sigma)$ for which $x$ and $f_\sigma(x)$ agree in all positions after $j$.
Of these, exactly $Z_j^0(\alpha)$ remain bad for every row $h$ with prefix $\alpha$.
\begin{claim}\label{clm:row-expectation}
For every $0\le j\le n$ and $\alpha\in\Ftwo^j$,
\begin{equation}\label{eq:row-expectation}
 E_{H_k}(\alpha)=\frac{W_{H_k}^{\rm pair}(\Ftwo^n)-Z_j}{2}+Z_j^0(\alpha).
\end{equation}
\end{claim}
\begin{proof}
Fix a pair $(x,\sigma)$ where $\sigma$ is $x$-bad with respect to $H_k$, that is, $d_\sigma(x)\ne0$ and $H_kd_\sigma(x)=0$.
Write $h = \alpha \circ \alpha'$ where $\alpha\in \Ftwo^j$ is fixed and $\alpha'$ is uniform over $\Ftwo^{n-j}$. Then
\[
\ip{h}{d_\sigma(x)} = \ip{\alpha}{d_\sigma(x)_{1:j}} + \ip{\alpha'}{d_\sigma(x)_{j+1:n}}.
\]
If $d_\sigma(x)_{j+1:n}\ne0$, then the second inner product is uniform in $\Ftwo$, which implies that $\ip{h}{d_\sigma(x)} = 0$ with probability $1/2$.
The number of pairs $(x, \sigma) \in  \Ftwo^n\times \Sigma$ for which $\sigma$ is $x$-bad and $d_{\sigma}(x)_{j+1:n} \neq 0$ is exactly $W_{H_k}^{\rm pair}(\Ftwo^n)-Z_j$. This gives the first term in~\Cref{clm:row-expectation}.

If $d_\sigma(x)_{j+1:n}=0$, then $\ip{h}{d_\sigma(x)}=\ip{\alpha}{d_\sigma(x)_{1:j}}$. Exactly $Z_j^0(\alpha)$ such pairs have inner product zero, proving the claim.
\end{proof}

We choose each new row to eliminate at least half of the remaining bad pairs.
For each such pair $(x,\sigma)$, the difference $d_\sigma(x)$ is nonzero, so a uniformly random row separates $x$ and $f_\sigma(x)$ with probability $1/2$.
To achieve this bound deterministically, we use Claim~\ref{clm:row-expectation} to choose the entries of the row one at a time, taking the bit that minimizes the expected number of surviving pairs.

\begin{lemma}\label{lem:matrix}
Let $m=\lceil\log(4|\Sigma|)\rceil$. 
There exists a matrix $H\in\Ftwo^{m\times n}$ such that
\begin{equation}\label{eq:list-pair-bound}
 W_H^{\rm pair}(\Ftwo^n)\le 2^{n-2}.
\end{equation}
Moreover, $H$ can be constructed deterministically in time $O_t(n^{2t+4}\log n)$.
\end{lemma}
\begin{proof}
Start with $H_0$ having no rows.
To choose the next row, start with the empty prefix $\alpha=\varepsilon$.
For $|\alpha|=j<n$, conditioning on the next uniformly chosen coordinate gives
\[
 E_{H_k}(\alpha)=\frac{E_{H_k}(\alpha\circ0)+E_{H_k}(\alpha\circ1)}{2}.
\]
Thus at least one of $E_{H_k}(\alpha\circ0)$ and $E_{H_k}(\alpha\circ1)$ is at most $E_{H_k}(\alpha)$. We choose the bit that minimizes the expectation.

At $j=0$, the condition $d_\sigma(x)\ne0$ gives $Z_0=Z_0^0(\varepsilon)=0$, so $E_{H_k}(\varepsilon)=\frac12 W_{H_k}^{\rm pair}(\Ftwo^n)$ by~\Cref{clm:row-expectation}.
After appending the chosen row $h$, we have $W_{H_{k+1}}^{\rm pair}(\Ftwo^n)=E_{H_k}(h)\le E_{H_k}(\varepsilon)$. Since there are at most $2^n|\Sigma|$ bad pairs initially, the matrix $H$ obtained after $m$ rows satisfies
\[
 W_H^{\rm pair}(\Ftwo^n)\le 2^{n-m}|\Sigma|\le 2^{n-2},
\]
where the last inequality follows from the choice of $m$.

By~\Cref{clm:row-expectation}, the term $(W_{H_k}^{\rm pair}(\Ftwo^n)-Z_{j+1})/2$ is the same for both choices of the next bit.
Thus it suffices to compare $Z_{j+1}^0(\alpha\circ0)$ and $Z_{j+1}^0(\alpha\circ1)$.
For each $\sigma\in\Sigma$, we compute its contribution to either sum by solving at most two affine systems, as in~\Cref{clm:pair-count}.
Hence, by Fact~\ref{clm:gaussian-count}, choosing each of the $mn$ entries of $H$ takes $O(|\Sigma|n^3)$ time.
By~\Cref{clm:pattern-counts}, $|\Sigma|=O_t(n^{2t})$ and hence $m=O_t(\log n)$.
Thus choosing $H$ takes $O(m|\Sigma|n^4)=O_t(n^{2t+4}\log n)$ time.
\end{proof}

\subsection{Choosing the map \texorpdfstring{$g$}{g}}\label{sec:merging}

With $H$ fixed, we assign each syndrome a label of length $b=\left\lceil\frac{\log(4|\Theta|)}{\ell}\right\rceil$.
We construct $g:\Ftwo^m\to\Ftwo^b$ by assigning its values one at a time.
A \emph{partial assignment} is a map $\phi:A\to\Ftwo^b$, where $A\subseteq\Ftwo^m$ is the set of syndromes whose labels have been chosen.
Given $\phi$, we complete $g$ randomly by keeping $g(a)=\phi(a)$ for $a\in A$ and choosing the values $g(a)$ for $a\in\Ftwo^m\setminus A$ independently and uniformly from $\Ftwo^b$.
For every ordered tuple $\mathbf a=(a_0,\ldots,a_\ell)$ of pairwise distinct elements of $\Ftwo^m$, define
\[
 p_\phi(\mathbf a)=\Pr\bigl[g(a_0)=\cdots=g(a_\ell)\bigr],
\]
where the probability is over this random completion of $g$.

By~\eqref{eq:label-tuple-count}, $T_H(\Ftwo^n;\mathbf a)$ is the number of pairs $(x,\theta)\in\Ftwo^n\times\Theta$ for which $x,f_{\theta,1}(x),\ldots,f_{\theta,\ell}(x)$ have syndromes $a_0,a_1,\ldots,a_\ell$, respectively.
Define
\[
 F_H(\phi)\triangleq\sum_{\substack{a_0,\ldots,a_\ell\in\Ftwo^m\\
                          \text{ pairwise distinct}}}
 T_H(\Ftwo^n;\mathbf a)p_\phi(\mathbf a),
\]
where the sum runs over ordered tuples. The following claim shows that this sum is the expected number of pairs $(x,\theta)$ for which $\theta$ is $x$-bad, over a random completion of $g$.
\begin{claim}\label{clm:merging-expectation}
Let $\phi:A\to\Ftwo^b$ be a partial assignment, and let $g$ be its random completion.
Then
\begin{enumerate}
    \item $F_H(\phi)=\mathbb E_g[W_{H,g}^{\rm list}(\Ftwo^n)]$.

    \item For $\mathbf a=(a_0,\ldots,a_\ell)$ of pairwise distinct syndromes, let $u=|\{i\in\{0,\ldots,\ell\}:a_i\notin A\}|$. Then
    \begin{equation}\label{eq:partial-table-probability}
     p_\phi(\mathbf a)=
     \begin{cases}
     0,&\text{if two assigned labels in $\mathbf a$ differ},\\
     2^{-bu},&\text{if $u\le\ell$ and all assigned labels in $\mathbf a$ agree},\\
     2^{-b\ell},&\text{if $u=\ell+1$}.
     \end{cases}
    \end{equation}
    Moreover, $2^{b\ell}F_H(\phi)$ is an integer.

    \item
        \begin{equation}\label{eq:table-initial-bound}
         F_H(\emptyset)\le 2^n|\Theta|/2^{b\ell}\le2^{n-2}.
        \end{equation}
\end{enumerate}
\end{claim}
\begin{proof}
By Claim~\ref{clm:list-count}, each tuple $\mathbf a$ of pairwise distinct syndromes contributes $T_H(\Ftwo^n;\mathbf a)$ to $W_{H,g}^{\rm list}(\Ftwo^n)$ exactly when all of its entries have the same label.
This event has probability $p_\phi(\mathbf a)$.
Taking expectations gives the first item.

If $a_i,a_j\in A$ and $\phi(a_i)\ne\phi(a_j)$, then $g(a_i)\ne g(a_j)$ for every completion, so $p_\phi(\mathbf a)=0$.
If $u\le\ell$ and all assigned labels in $\mathbf a$ agree, each of the $u$ unassigned labels must equal their common value.
These choices are independent, each with probability $2^{-b}$, so $p_\phi(\mathbf a)=(2^{-b})^u=2^{-bu}$.
If $u=\ell+1$, first choose $g(a_0)$.
For any value of $g(a_0)$, the remaining $\ell$ labels equal it independently with probability $2^{-b}$, giving $p_\phi(\mathbf a)=2^{-b\ell}$.
Since $u\le\ell$ in the second case, every probability is an integer multiple of $2^{-b\ell}$, so $2^{b\ell}F_H(\phi)$ is an integer.

For the empty assignment, $p_\emptyset(\mathbf a)=2^{-b\ell}$ for every tuple.
Each pair $(x,\theta)\in\Ftwo^n\times\Theta$ determines one syndrome tuple, so
\[
 F_H(\emptyset)
 =2^{-b\ell}\sum_{\mathbf a\text{ distinct}}T_H(\Ftwo^n;\mathbf a)
 \le2^{-b\ell}2^n|\Theta|.
\]
The second inequality in~\Cref{clm:merging-expectation}(3) follows from $2^{b\ell}\ge4|\Theta|$.
\end{proof}

We now assign the labels one syndrome at a time, choosing each label so that $F_H(\phi)$ does not increase.
\begin{lemma}\label{lem:merging}
There exists a map $g:\Ftwo^m\to\Ftwo^b$ satisfying
    \[
     W_{H,g}^{\rm list}(\Ftwo^n)\le2^{n-2}.
    \]
Moreover, such a map can be found deterministically in $O_{t,\ell}(n^{3t(\ell+1)+1})$ time.
\end{lemma}
\begin{proof}
Start with the empty assignment $\phi=\emptyset$.
Suppose that $\phi:A\to\Ftwo^b$ has been chosen, and let $a$ be the first syndrome in $\Ftwo^m\setminus A$ in lexicographic order.
By Claim~\ref{clm:merging-expectation}(1), conditioning on the next uniformly chosen label $g(a)$ gives
\[
 F_H(\phi)=\frac{1}{2^b}\sum_{c\in\Ftwo^b}F_H\bigl(\phi\cup\{(a,c)\}\bigr).
\]
Here $\phi\cup\{(a,c)\}$ extends $\phi$ by assigning the label $c$ to syndrome $a$.
Thus there exists $c\in \Ftwo^b$ that satisfies $F_H(\phi\cup\{(a,c)\})\le F_H(\phi)$.
We choose the first such $c$ in lexicographic order and extend $\phi$ accordingly.
After all $2^m$ labels are assigned, $\phi=g$, and Claim~\ref{clm:merging-expectation}(1) gives $F_H(g)=W_{H,g}^{\rm list}(\Ftwo^n)$.
Since the expectation never increases, Claim~\ref{clm:merging-expectation}(3) gives
\[
 W_{H,g}^{\rm list}(\Ftwo^n)=F_H(g)\le F_H(\emptyset)\le2^{n-2}.
\]

We now analyze the complexity. By the definition of $b$ and~\Cref{clm:pattern-counts},
\[
 2^b\le 2(4|\Theta|)^{1/\ell}
 =O_t\left(n^{t(1+1/\ell)}/\ell\right)
 =O_t(n^{2t})\;.
\]
For fixed $t$ and $\ell$, we also have $|\Theta|=O_{t,\ell}(n^{t(\ell+1)})$.
There are at most $2^{m(\ell+1)}$ ordered $(\ell+1)$-tuples of pairwise distinct syndromes.
Hence, by~\Cref{clm:counting-complexity}(i), we can compute and store $T_H(\Ftwo^n;\mathbf a)$ for all such tuples in time
\[
 O_{t,\ell}\bigl(|\Theta|(n^3+n2^{m(\ell+1)})\bigr)
 =O_{t,\ell}(n^{3t(\ell+1)+1})\;,
\]
where we used our choice of $m = \lceil \log(4|\Sigma|) \rceil$ which implies that $2^m=O_t(n^{2t})$.

Fix a label $c\in\Ftwo^b$ and let $\phi'=\phi\cup\{(a,c)\}$.
For each tuple $\mathbf a$ containing $a$, we need to compute the difference
\[
 T_H(\Ftwo^n;\mathbf a)\left(p_{\phi'}(\mathbf a)-p_\phi(\mathbf a)\right).
\]
Since all other terms remain unchanged, $F_H(\phi')\le F_H(\phi)$ if and only if the sum of these differences is nonpositive.

By~\Cref{clm:merging-expectation}(2) we can compute the two probabilities by checking how many entries are unassigned and whether the assigned labels agree.
Also, we have that both probabilities are integer multiples of $2^{-b\ell}$.
Thus, multiplying each difference by $2^{b\ell}$ allows us to work with integers without changing the sign of the sum.
Moreover, each of $2^{b\ell}p_{\phi'}(\mathbf a)$ and $2^{b\ell}p_\phi(\mathbf a)$ is either zero or $2^k$ for some $0\le k\le b\ell$.
In the latter case, we obtain the product $2^k T_H(\Ftwo^n;\mathbf a)$ by appending $k$ zeros to the binary representation of $T_H(\Ftwo^n;\mathbf a)$.
Since $T_H(\Ftwo^n;\mathbf a)\le 2^n|\Theta|$ and $b\ell=O_{t,\ell}(\log n)$, both products have $O_{t,\ell}(n)$ bits.
Thus we can compute their difference in $O_{t,\ell}(n)$ time.

There are $\ell+1$ choices for the position of $a$ and at most $2^{m\ell}$ choices for the remaining entries.
Testing one label therefore takes $O_{t,\ell}(n2^{m\ell})$ time.
We test at most $2^b$ labels for each of the $2^m$ syndromes. Since $2^b=O_t(n^{2t})$ and $2t\le t(\ell+1)$, this takes $O_{t,\ell}(n2^b2^{m(\ell+1)})=O_{t,\ell}(n^{3t(\ell+1)+1})$ time.
\end{proof}

Adding the bounds for $W_H^{\rm pair}(\Ftwo^n)$ and $W_{H,g}^{\rm list}(\Ftwo^n)$ gives a lower bound on $L_{H,g}(\Ftwo^n)$.
\begin{corollary}
    For $H$ as in~\Cref{lem:matrix} and $g$ as in~\Cref{lem:merging},
    \begin{equation}\label{eq:global-bound}
     L_{H,g}(\Ftwo^n)
     =2^n-W_H^{\rm pair}(\Ftwo^n)-W_{H,g}^{\rm list}(\Ftwo^n)
     \ge2^{n-1}.
    \end{equation}
\end{corollary}

\subsection{Choosing \texorpdfstring{$\beta$}{beta}}\label{sec:class-selection}

Fix $H$ and $g$ as constructed above. We now choose a label $\beta$ by averaging $L_{H,g}(D_{H,g,\beta})$ over all $2^b$ labels.

\begin{lemma}\label{lem:class}
There exists $\beta\in \Ftwo^b$ for which we have
\[
 L_{H,g}(D_{H,g,\beta})\ge 2^{n-b-1}.
\]
Moreover, using the values $T_H(\Ftwo^n;\mathbf a)$ computed when choosing $g$, we can find such a $\beta$ deterministically in $O_{t,\ell}(n^{2t(\ell+1)+1})$ time.
\end{lemma}
\begin{proof}
Recall that for every $\beta$, we defined $D_{H,g,\beta} = \{x\in \Ftwo^n : g(Hx) = \beta\}$.
Thus, each $x\in\Ftwo^n$ belongs to exactly one $D_{H,g,\beta}$.
Summing $1-W_{H,g}(x)$ over these classes therefore gives
\[
 \sum_{\beta\in\Ftwo^b}L_{H,g}(D_{H,g,\beta})
 =\sum_{x\in\Ftwo^n}\bigl(1-W_{H,g}(x)\bigr)
 =L_{H,g}(\Ftwo^n)\ge 2^{n-1},
\]
where the inequality is~\eqref{eq:global-bound}.
Since there are $2^b$ labels, the largest summand is at least $2^{n-b-1}$.

Now, we analyze the running time. As in the proof of~\Cref{clm:counting-complexity}(ii), we compute $|D_{H,a}|$ and $W_H^{\rm pair}(D_{H,a})$ for all $a\in\Ftwo^m$ in $O_t(|\Sigma|(n^3+n2^m))$ time.
In~\Cref{clm:class-count} with $S=\Ftwo^n$, we add $|D_{H,a}|-W_H^{\rm pair}(D_{H,a})$ only for $\beta=g(a)$ and subtract $T_H(\Ftwo^n;\mathbf a)$ only for $\beta=g(a_0)=\cdots=g(a_\ell)$.
Thus we use each syndrome once and each value $T_H(\Ftwo^n;\mathbf a)$ stored when choosing $g$ at most once.
Since the integers involved have $O_{t,\ell}(n)$ bits, we can compute all $2^b$ values $L_{H,g}(D_{H,g,\beta})$ and choose the lexicographically first maximizing label in $O_{t,\ell}(n(2^m+2^{m(\ell+1)}+2^b))$ additional time.
Since $2^m+2^b=O_t(n^{2t})$ and $t\ge2$, choosing $\beta$ takes time
\[
 O_{t,\ell}\bigl(|\Sigma|(n^3+n2^m)+n2^{m(\ell+1)}+n2^b\bigr)
 =O_{t,\ell}(n^{2t(\ell+1)+1}). \qedhere
\]
\end{proof}

\subsection{Encoding}\label{sec:encoding}

Fix $\beta$ as in Lemma~\ref{lem:class}, and assume $n-b-1\ge0$.
For $0\le j\le n$ and a prefix $p\in\Ftwo^j$, define
\[
 D_{H,g,\beta}(p)=\{x\in D_{H,g,\beta}:x_{1:j}=p\}.
\]
For every prefix $p$, define
\[
 L_\beta(p)\triangleq L_{H,g}(D_{H,g,\beta}(p)).
\]
By the definition of $L_{H,g}$, $L_\beta(p)$ is a lower bound on the number of words in $C_{H,g,\beta}$ extending $p$.

We identify each $(n-b-1)$-bit message with its binary index $\mu\in\{0,\ldots,2^{n-b-1}-1\}$.
Given $\mu$, the encoder proceeds as follows.
\begin{enumerate}[label=\textbf{Step \arabic*.},leftmargin=*]
    \item Set $p=\varepsilon$ and $r=\mu$.
    \item Compute $L_\beta(p\circ0)$ and set $q=\max\{0,L_\beta(p\circ0)\}$.
    \item If $r<q$, append zero to $p$ and leave $r$ unchanged. Otherwise, append one to $p$ and set $r\leftarrow r-q$.
    \item If $|p|<n$, return to Step~2.
    Otherwise, return $p$ as $\Enc(\mu)$.
\end{enumerate}
For each $x\in\Ftwo^n$, define
\begin{equation}\label{eq:inverse-index}
 \Enc^{-1}(x)=\sum_{\substack{1\le j\le n\\x_j=1}}
             \max\{0,L_\beta(x_{1:j-1}\circ0)\}.
\end{equation}

The following lemma shows that the encoder succeeds and that $\Enc^{-1}$ recovers the message index of every encoded word.
\begin{lemma}\label{lem:encoding}
The encoder satisfies the following.
\begin{enumerate}
    \item
    \begin{equation}\label{eq:encoder-image}
     \mathcal C=\{\Enc(\mu):0\le\mu<2^{n-b-1}\}
            \subseteq C_{H,g,\beta}\subseteq D_{H,g,\beta}.
    \end{equation}
    \item For every $\mu\in\{0,\ldots,2^{n-b-1}-1\}$,
    \[
     \Enc^{-1}(\Enc(\mu))=\mu.
    \]
    In particular, $\Enc$ is injective.
\end{enumerate}
Moreover, $\Enc$ and $\Enc^{-1}$ can each be computed deterministically in $O_{t,\ell}(n^{3t(\ell+1)+2})$ time.
\end{lemma}
\begin{proof}
For $|p|<n$, the sets $D_{H,g,\beta}(p\circ0)$ and $D_{H,g,\beta}(p\circ1)$ partition $D_{H,g,\beta}(p)$.
Since $L_{H,g}$ is additive on disjoint sets, we have
\begin{equation}\label{eq:prefix-additivity}
 L_\beta(p)=L_\beta(p\circ0)+L_\beta(p\circ1).
\end{equation}
For a word $x\in\Ftwo^n$, the set $D_{H,g,\beta}(x)$ is $\{x\}$ if $g(Hx)=\beta$ and is empty otherwise.
Thus
\begin{equation}\label{eq:leaf-value}
 L_\beta(x)=
 \begin{cases}
 1-W_{H,g}(x),&g(Hx)=\beta,\\
 0,&g(Hx)\ne\beta.
 \end{cases}
\end{equation}
In particular, $L_\beta(x)\le1$, with equality if and only if $x\in C_{H,g,\beta}$.

Fix a message index $\mu$. We prove by induction on $|p|$ that $0\le r<L_\beta(p)$ at every step. At the empty prefix we have $0\le r=\mu<2^{n-b-1}\le L_\beta(\varepsilon)$ by Lemma~\ref{lem:class}.

Suppose that the inequality holds at $p$.
If $r<q$, then $q>0$, so $q=L_\beta(p\circ0)$. Thus $0\le r<L_\beta(p\circ0)$.
If $r\ge q$, we use the induction hypothesis that $r<L_\beta(p)$ and the bound $q\ge L_\beta(p\circ0)$ from Step~2 to get
\[
 0\le r-q< L_\beta(p)-L_\beta(p\circ0)
 =L_\beta(p\circ1),
\]
where the last equality follows from~\eqref{eq:prefix-additivity}.
Thus the inequality holds after either choice of the next bit.
At $x=\Enc(\mu)$, we have $0\le r<L_\beta(x)\le1$.
Since $r$ and $L_\beta(x)$ are integers, $r=0$ and $L_\beta(x)=1$. Hence $x\in C_{H,g,\beta}$.

The index $r$ changes only when the encoder appends the bit one at position $j$, when it subtracts $\max\{0,L_\beta(x_{1:j-1}\circ0)\}$.
Since its final value is zero, its initial value is
\[
 \mu=\sum_{\substack{1\le j\le n\\x_j=1}}
             \max\{0,L_\beta(x_{1:j-1}\circ0)\}
     =\Enc^{-1}(x).
\]
Thus $\Enc^{-1}(\Enc(\mu))=\mu$, and equal codewords have equal message indices.

In Step~2, the encoder evaluates $L_\beta(p\circ0)$ once for each bit it appends.
By~\eqref{eq:inverse-index}, computing $\Enc^{-1}(x)$ requires one evaluation of $L_\beta$ for each $j$ with $x_j=1$.
To compute $L_\beta(p)$ for a prefix $p\in\Ftwo^j$, we apply~\Cref{clm:counting-complexity}(ii) to the affine set $S=\{x\in\Ftwo^n:x_{1:j}=p\}$.
Substituting the bounds from~\Cref{clm:pattern-counts} and using $2^m+2^b=O_t(n^{2t})$, we obtain a running time of $O_{t,\ell}(n^{3t(\ell+1)+1})$ per evaluation.
Since both $\Enc$ and $\Enc^{-1}$ require at most $n$ such evaluations, each takes $O_{t,\ell}(n^{3t(\ell+1)+2})$ time.
\end{proof}

\subsection{Decoding}\label{sec:decoding}
Fix $H$, $g$, and $\beta$ as constructed above. Given a received word $y$, we decode it as follows.
\begin{enumerate}[label=\textbf{Step \arabic*.},leftmargin=*]
    \item If $|y|<n-t$ or $|y|>n+t$, return the empty list and stop.
    \item Recall that $\mathcal B_{|y|}$ is the family of all scripts of at most $t$ edits that take $y$ to a word of length $n$. Form the set
    \[
    \mathcal{L}'' = \left\lbrace B(y) \mid B\in\mathcal B_{|y|} \right\rbrace.
    \]
    \item If the words in $\mathcal L''$ with label $\beta$ have more than $\ell$ distinct syndromes, return the empty list and stop.
Otherwise, keep the words with label $\beta$ that are alone in their syndrome class in $\mathcal L''$, forming the set
    \[
    \mathcal{L}' = \left\lbrace x\in\mathcal{L}'' \mid g(Hx)=\beta, \mathcal L''\cap D_{H,Hx}=\{x\} \right\rbrace \subseteq \mathcal L''.
    \]
    \item Return
    \[
    \mathcal{L} = \left\{x\in\mathcal{L}' \mid 0\le \Enc^{-1}(x)<2^{n-b-1}
    \text{ and } \Enc(\Enc^{-1}(x))=x\right\}.
    \]
    For each $x\in\mathcal L$, return its computed message index $\Enc^{-1}(x)$ as well.
\end{enumerate}

Every codeword $x$ satisfies $W_{H,g}(x)=0$, so Step~3 retains $x$ whenever $d_{\rm E}(x,y)\le t$. Re-encoding in Step~4 tests whether a surviving word belongs to the image of $\Enc$.
\begin{lemma}\label{lem:decoding}
For every received word $y$, the list $\mathcal{L}$ returned by the decoder satisfies
\begin{enumerate}
    \item $\mathcal{L}=\{x\in\mathcal C:d_{\rm E}(x,y)\le t\}$.
    \item $|\mathcal{L}|\le\ell$.
\end{enumerate}
Moreover, list decoding can be done deterministically in time $O_{t,\ell}(n^{3t(\ell+1)+2})$.
\end{lemma}
\begin{proof}
If $|y|<n-t$ or $|y|>n+t$, every length-$n$ word has edit distance greater than $t$ from $y$, so Step~1 correctly returns the empty list. Suppose $n-t\le |y|\le n+t$.
Every word in $\mathcal{L}''$ is within $t$ edits of $y$.
Conversely, if $d_{\rm E}(x,y)\le t$ for some $x\in\Ftwo^n$, reversing a sequence of at most $t$ edits taking $x$ to $y$ gives a script $B\in\mathcal B_{|y|}$ with $B(y)=x$.
Thus $\mathcal{L}''=\{x\in\Ftwo^n:d_{\rm E}(x,y)\le t\}$.

If $x\in\mathcal{L}$, then $d_{\rm E}(x,y)\le t$ since $x\in\mathcal{L}''$, and $x\in\mathcal C$ since Step~4 checks that $x$ is the encoding of a valid message index.
Conversely, suppose $x=\Enc(\mu)$ and $d_{\rm E}(x,y)\le t$. By~\Cref{lem:encoding}(1), $g(Hx)=\beta$ and $W_{H,g}(x)=0$.
By Claim~\ref{clm:zero-weight-syndromes}(1), $x$ is the only word in $\mathcal{L}''$ with syndrome $Hx$.
By item~2 of the same claim, the words in $\mathcal{L}''$ with label $\beta$ have at most $\ell-1$ syndromes other than $Hx$.
Thus $x\in\mathcal{L}'$.
By Lemma~\ref{lem:encoding}(2), $\Enc^{-1}(x)=\mu$, so Step~4 retains $x$ and returns its message index. This proves the first item.

Every $x\in\mathcal{L}$ belongs to $\mathcal C\subseteq C_{H,g,\beta}$ and is within $t$ edits of $y$.
By Proposition~\ref{prop:list-bound}, at most $\ell$ words in $C_{H,g,\beta}$ are within $t$ edits of $y$.
This proves the second item.

We now analyze the running time of the decoder.
Step~1 clearly takes $O_t(n)$.
In Step~2, there are $O_t(n^t)$ scripts in $\mathcal B_{|y|}$, since we have $O_t(n)$ choices for each of at most $t$ edits.
We apply each script to $y$ in $O_t(n)$ time and sort the outputs to remove duplicates.
For each $x\in\mathcal L''$, we compute the syndrome $Hx$ by taking the inner product of $x$ with each of the $m=O_t(\log n)$ rows of $H$.
Since we store $g$ as a table in memory, we use $Hx$ as an index to retrieve the label $g(Hx)$.
In Step~3, we sort the words with label $\beta$ by syndrome.
In both steps, we sort $O_t(n^t)$ words using $O_t(n^t\log n)$ comparisons, each taking $O_t(n)$ time.
Thus Steps~1--3 take $O_t(n^{t+1}\log n)$ time.
Since Step~3 keeps at most one word for each of at most $\ell$ syndromes, $|\mathcal L'|\le\ell$.
Thus in Step~4 we compute $\Enc^{-1}$ and $\Enc$ at most $\ell$ times each. By~\Cref{lem:encoding}, the total decoding time is $O_{t,\ell}(n^{3t(\ell+1)+2})$.
\end{proof}

\subsection{Proof of Theorem~\ref{thm:main}}\label{sec:complexity}

\mainTheorem*
\begin{proof}
Since $|\mathcal C|=2^{n-b-1}$, the definition of $b$ and~\Cref{clm:pattern-counts} give
\[
 r(\mathcal C)=b+1\le \frac{\log(4|\Theta|)}{\ell}+2
 \le t\left(1+\frac1\ell\right)\log n-\log\ell+O_t(1).
\]

By Lemmas~\ref{lem:matrix}, \ref{lem:merging}, and~\ref{lem:class}, choosing $H$, $g$, and $\beta$ takes $O_{t,\ell}(n^{3t(\ell+1)+1})$ time in total.
The encoding and list-decoding correctness and running times follow from Lemmas~\ref{lem:encoding} and~\ref{lem:decoding}, respectively.
\end{proof}

\begingroup
\small
\raggedright

\endgroup
\end{document}